\documentclass[10pt,conference]{IEEEtran}
\IEEEoverridecommandlockouts
\usepackage{cite}
\usepackage{amsmath,amssymb,amsfonts}
\usepackage{algorithmic}
\usepackage{graphicx}
\usepackage{textcomp}
\usepackage{xcolor}
\usepackage{hyperref}
\def\BibTeX{{\rm B\kern-.05em{\sc i\kern-.025em b}\kern-.08em
    T\kern-.1667em\lower.7ex\hbox{E}\kern-.125emX}}
\usepackage{enumitem}
\usepackage{booktabs}

\usepackage{tikz}
\usetikzlibrary{shapes.multipart,shapes.geometric,arrows.meta,calc}
\usepackage{dirtree}
\usepackage{alltt}

\usepackage[most]{tcolorbox}
\usepackage{fontawesome5}
\newtcolorbox{usecase}[1]{enhanced, float=h, colback=blue!3, colframe=blue!45!black,
  boxrule=0.5pt, arc=2pt, left=2pt, right=2pt, top=1pt, bottom=1pt,
  fonttitle=\bfseries\small, title={\faClipboardList\ #1}}

\newcommand{\sk}[1]{\texttt{#1}}                      % skill and type names
\newcommand{\conf}{\sqsubseteq}                       % conformance (specialization) relation

\begin{document}

\title{DEFT: a Metamodel for Agentic Skills}
%\title{Towards a Metamodel for Agentic Skills}
%\title{Agent Skills as Software Artifacts: A Metamodel}
%\title{Engineering Agent Skills: A Metamodel}

% Variants with Software Engineering in the title
%\title{(Towards a) Metamodel of Skills for Agentic Software Engineering}

\author{
\IEEEauthorblockN{Quim Motger}
\IEEEauthorblockA{\textit{Universitat Politècnica de Catalunya} \\
Barcelona, Spain \\
joaquim.motger@upc.edu \\
ORCID: 0000-0002-4896-7515}
\and
\IEEEauthorblockN{Marc Oriol}
\IEEEauthorblockA{\textit{Universitat Politècnica de Catalunya} \\
Barcelona, Spain \\
marc.oriol@upc.edu \\
ORCID: 0000-0003-1928-7024}
\and
\IEEEauthorblockN{Xavier Franch}
\IEEEauthorblockA{\textit{Universitat Politècnica de Catalunya} \\
Barcelona, Spain \\
xavier.franch@upc.edu \\
ORCID: 0000-0001-9733-8830}
}

\maketitle

\begin{abstract}
% CONTEXT/MOTIVATION
Agent skills package software engineering activities, such as specifying requirements or testing, as folders of natural-language instructions that coding agents load on demand. The open specification leaves skills unrelated, so organizations reuse them by copying and chain them in prose. They cannot govern which parts of a procedure a variant may change, which skills may be combined, or what each step must deliver.
Software engineering addressed similar problems in code and processes with models that can be checked before execution.
% METHOD
We present \textsc{DEFT}, a metamodel for agent skills with two dimensions. \emph{Specialization} organizes skills in typed hierarchies whose sections are final, abstract or default, as in the template method pattern. \emph{Composition} chains skills in workflows whose edges carry typed artifacts and contracts.
Skill families narrow their inputs, so both dimensions must be checked together.
% CONTRIBUTION/RESULTS
We implement a checker and a generator of standard \texttt{SKILL.md} files and apply them to a requirements-to-test workflow built on public skills.
We evaluate functional correctness, functional completeness and maintainability.
The checker rejects all 311 seeded faults, \textsc{DEFT} covers 12 of 14 structuring conventions from practice, and rebuilds public skills with 20\% fewer tokens to maintain.
% CONCLUSIONS
We envision that \textsc{DEFT} lets practitioners reuse and check skill libraries as they do code, before any agent executes a skill.
\end{abstract}


\section{Introduction}

Skills, folders of instructions, scripts and resources that an agent loads when a task requires them~\cite{Zhang2025AgentSkills}, have become a core artifact of agentic software engineering. 
The format, published as an open standard, has spread across agents and marketplaces~\cite{AgentSkillsSpec,Xu2026SkillsSurvey}, and agentic software engineering envisions version-controlled artifacts, such as workflow playbooks, that structure how people and agents collaborate~\cite{Hassan2025SASE}.
However, adoption has outpaced engineering practice.
Hong et al. analysed 238 \texttt{SKILL.md} files and found at least one defect (i.e., smell) in all but one, with 10.5 per file on average~\cite{Hong2026Smells}. %, which persists as skills evolve. 
Liu et al. analysed 31,132 marketplace skills and found that 26.1\% presented some vulnerability~\cite{Liu2026SkillsWild}.
Similar studies show that skills are mostly reused by copying, with the majority of skills being cloned~\cite{Zhu2026Clones}, hence propagating skill smells~\cite{Hong2026Smells}, while developers spend much effort rewriting skills for reuse~\cite{Wu2026Adaptation}.

Skills can encode the activities of a development process, and organizations need to manage them as they govern processes and code.
They must decide which parts of a procedure are mandatory, which skills may be chained, and what each step must deliver for people to supervise. 
Two needs follow from this.
The first is \emph{specialization}. Engineering knowledge is shared through bodies of knowledge and standards~\cite{SWEBOK4,ISO25010}, yet each organization adopts its own variants. 
For requirements, an organization may use EARS~\cite{Mavin2009EARS}, user stories~\cite{Lucassen2016QUS} or Volere~\cite{Robertson2012Volere}. These variants share procedural knowledge and differ in how they structure each requirement.
The second need is \emph{composition}: processes chain activities, and a chain is sound only if the postconditions of each activity meet the preconditions of the next one. Spec-driven toolkits chain skills, but these chains are described in prose~\cite{SpecKit,Superpowers}.
Software engineering already addresses these needs for code and processes with inheritance, contracts, and process models. %, which agent skills still lack.

%In this context, w
In this context, we propose \textbf{\textsc{DEFT}, a metamodel for agent skills} that applies established object-oriented and model-driven engineering concepts~\cite{Atkinson2003MDD,Schmidt2006MDE} along both dimensions.
Specialization defines typed skill hierarchies with explicit resolution semantics.
Composition defines workflows with typed data flow and contracts.
The two meet where a specialized skill narrows its input type, so the validity of a workflow depends on the specializations it binds.
This paper contributes: (a) the first version of the \textsc{DEFT} metamodel (Section~\ref{sec:des-dev}); (b) a running example built on public skills, with emerging results on functional correctness, functional completeness and maintainability (Section~\ref{sec:dem-eval}); (c) an open replication package and catalogue\footnote{Repository: \url{https://github.com/deft-skills/deft}\newline Website: \url{https://deft-skills.github.io/deft/}}; and (d) a research plan (Section~\ref{sec:future}).

%Solution: DEFT, a metamodel for agentic skills. Two dimensions: (1) specialization, (2) composition. Together they solve X, Y and Z. This study contributes: (a) a first version of the metamodel (Section~\ref{sec:des-dev}); (b) a case study tailored to the software engineering domain, demonstrating technical feasibility and evaluating agentic workflow adherence to modelling restrictions (Section~\ref{sec:dem-eval}); (c) an open-access catalogue\footnote{\url{http://url.org}} to metamodel, model instances, and skills adhering to the illustrative models; and (d) a research plan to establish the evolution of the catalogue into an evolvable software engineering resource for agentic development (Section~\ref{sec:future}).

\begin{figure*}[t]
  \centering
  % DEFT metamodel, complete: every class, attribute and reference of metamodel/deft.ecore.
% Left: specialization package; right: composition package. Enumerations are given in the caption.
\begin{tikzpicture}[
  font=\scriptsize\sffamily, >=Stealth,
  cls/.style={draw, rectangle split, rectangle split parts=2, rectangle split part fill={black!9,white},
    rectangle split part align={center,left}, inner xsep=2pt, inner ysep=1pt, text width=#1, anchor=north west},
  hd/.style={draw, fill=black!9, inner xsep=2pt, inner ysep=1.5pt, text width=#1, align=center, anchor=north west},
  r/.style={font=\tiny\sffamily, inner sep=0.8pt},
  own/.style={{Diamond[length=2.2mm,width=1.5mm]}-{Stealth[length=1.5mm]}},
  ref/.style={-{Stealth[length=1.5mm]}},
  gen/.style={-{Triangle[open,length=1.8mm,width=1.8mm]}},
  pkg/.style={font=\scriptsize\sffamily\itshape, text=black!55, inner sep=1pt},
]
% ================================================================ specialization
\node[cls=1.95cm] (meta) at (0,0) {\textbf{MetadataEntry}\nodepart{two}key, value};
\node[cls=1.95cm] (res) at (0,-0.9) {\textbf{Resource}\nodepart{two}\textbf{path}, kind,\\ source};
\node[cls=1.95cm] (ori) at (0,-2.3) {\textbf{Origin}\nodepart{two}\textbf{repo}, path,\\ \textbf{commit}, \textbf{license},\\ mode};
\node[cls=2.95cm] (skill) at (3.2,0) {\textbf{\textit{Skill}}\nodepart{two}\textbf{name}, \textbf{description},\\ isAbstract, pre [*],\\ post [*], license,\\ compatibility, allowedTools};
\node[cls=1.9cm] (par) at (7.4,0) {\textbf{Parameter}\nodepart{two}\textbf{name}, \textbf{direction},\\ lower, upper};
\node[cls=1.95cm] (type) at (10.2,0) {\textbf{ArtifactType}\nodepart{two}\textbf{name}, isAbstract,\\ description};
\node[hd=1.6cm] (atom) at (3.95,-2.05) {\textbf{AtomicSkill}};
\node[cls=2.35cm] (sec) at (6.5,-2.05) {\textbf{Section}\nodepart{two}\textbf{name}, title, \textbf{kind},\\ content, source};
\node[cls=2.05cm] (prop) at (10.2,-2.05) {\textbf{Property}\nodepart{two}\textbf{name}, type, lower,\\ upper, values [*],\\ description};
\node[cls=1.55cm] (lib) at (3.2,-3.25) {\textbf{Library}\nodepart{two}name, license};
\node[cls=2.35cm] (refi) at (6.5,-3.3) {\textbf{Refinement}\nodepart{two}\textbf{kind}, content,\\ source, isFinal};

% Skill: parent, parts and subclass
\draw[ref] ([xshift=9mm]skill.north west) -- ++(0,0.25) -- ++(-0.5,0) -- ++(0,-0.25);
\node[r, anchor=south] at ([xshift=6.5mm, yshift=2.5mm]skill.north west) {parent 0..1};
\draw[own] (skill.west |- meta.east) -- node[r, above, pos=0.88] {*} (meta.east);
\path ([yshift=2mm]res.east) coordinate (rs);
\draw[own] (skill.west |- rs) -- node[r, above, pos=0.88] {*} (rs);
\path ([yshift=-3mm]skill.south west) coordinate (os);
\draw[own] ([xshift=2mm]skill.south west) |- (2.55,-1.85) |- node[r, above, pos=0.93] {*} (ori.east);
\coordinate (gj) at ($(atom.north |- skill.south)+(0,-0.25)$);
\draw (atom.north) -- (gj);
\draw[gen] (gj) -- (atom.north |- skill.south);
\path ([yshift=-3mm]skill.north east) coordinate (pa);
\draw[own] (pa) -- node[r, above, pos=0.88] {*} (pa -| par.west);
% types
\path ([yshift=-3mm]type.north west) coordinate (ta);
\draw[ref] (ta -| par.east) -- node[r, above] {type 1} (ta);
\draw[ref] ([xshift=-4mm]type.north east) -- ++(0,0.25) -- ++(-0.5,0) -- ++(0,-0.25);
\node[r, anchor=south] at ([xshift=-6.5mm, yshift=2.5mm]type.north east) {parent 0..1};
\draw[own] (prop.north |- type.south) -- node[r, right, pos=0.82] {*} (prop.north);
% atomic skills
\draw[own] (atom.east) -- node[r, above, pos=0.82] {*} (atom.east -| sec.west);
\draw[own] ([xshift=-4mm]atom.south east) |- node[r, above, pos=0.93] {*} ([yshift=-3mm]refi.north west);
\draw[ref] (refi.north) -- node[r, right] {target 1} (sec.south);
% library
\draw[own] ([xshift=6mm]lib.north west) -- node[r, left, pos=0.9] {*} ([xshift=6mm]lib.north west |- skill.south);
\draw[own] (lib.south) -- ++(0,-0.42) -| (12.5,-0.55) -- (type.east |- 0,-0.55);
\node[r, anchor=east] at (12.47,-1.3) {types *};

\node[pkg, anchor=north west] at (-0.05,-3.7) {specialization};
\draw[black!35, dashed] (12.68,0.3) -- (12.68,-4.2);

% ================================================================ composition
\node[hd=2.05cm] (cmp) at (12.85,0) {\textbf{CompositeSkill}};
\node[hd=1.5cm] (dedge) at (16.3,0) {\textbf{DataEdge}};
\node[cls=1.75cm] (cedge) at (14.5,-1.1) {\textbf{ControlEdge}\nodepart{two}\textbf{kind}, guard,\\ bound};
\node[cls=0.9cm] (node) at (12.85,-2.55) {\textbf{\textit{Node}}\nodepart{two}\textbf{name}};
\node[cls=1.85cm] (snode) at (14.25,-2.55) {\textbf{SkillNode}\nodepart{two}\textbf{role} : Skill\\ bind : Skill};
\node[cls=1.35cm] (port) at (16.55,-2.55) {\textbf{Port}\nodepart{two}\textbf{parameter} :\\ Parameter};
\node[cls=1.7cm] (cnode) at (12.85,-3.45) {\textbf{ControlNode}\nodepart{two}\textbf{kind}};

\draw ([xshift=6mm]cmp.north west) |- (6.85,0.7) |- (gj);
\node[r, anchor=north west] at ($(gj)+(0.95,-0.03)$) {\{disjoint, complete\}};
\draw[own] (cmp.east) -- node[r, above] {data *} (cmp.east -| dedge.west);
\draw[own] ([xshift=3.5mm]cmp.south west) -- node[r, right, pos=0.85] {1..*} ([xshift=3.5mm]cmp.south west |- node.north);
\draw[own] ([xshift=-2.5mm]cmp.south east) -- node[r, right, pos=0.7] {control *} ([xshift=-2.5mm]cmp.south east |- cedge.north);
\path ([yshift=-2.5mm]cedge.north east) coordinate (ce);
\draw[own] (ce) -| node[r, left, pos=0.75] {carries 0..1} ([xshift=-6mm]dedge.south east);
\path ([yshift=-6.5mm]cedge.north west) coordinate (cw);
\draw[ref] (cw) -| node[r, right, pos=0.75, align=left] {source,\\ target 1} ([xshift=-2mm]node.north east);
\draw[own] ([xshift=-2.5mm]dedge.south east) -- node[r, left, pos=0.6] {source, target 1} ([xshift=-2.5mm]dedge.south east |- port.north);
\draw[ref] (port.south) -- ++(0,-0.3) -| node[r, below, pos=0.25] {node 0..1} (snode.south);
\draw[gen] (node.east -| snode.west) -- (node.east);
\draw[gen] (cnode.north -| node.south) -- (node.south);
\node[pkg, anchor=north east] at (18.05,-3.85) {composition};
\end{tikzpicture}
  \caption{\textsc{DEFT} metamodel ($\blacklozenge$ composition, $\triangleright$ specialization). Enumerations: section \emph{kind} \{final, abstract, default\}, refinement \emph{kind}  \{implements, overrides, extends\}, resource \{script, reference, asset\}, control node \{decision, final\}, control edge \{sequence, invokes, repair\}; \emph{direction} \{in, out, inout\}; \emph{mode} \{adapted, imported\}. Attributes are single-valued unless marked [*], and optional unless in bold.}
  \label{fig:metamodel}
\end{figure*}
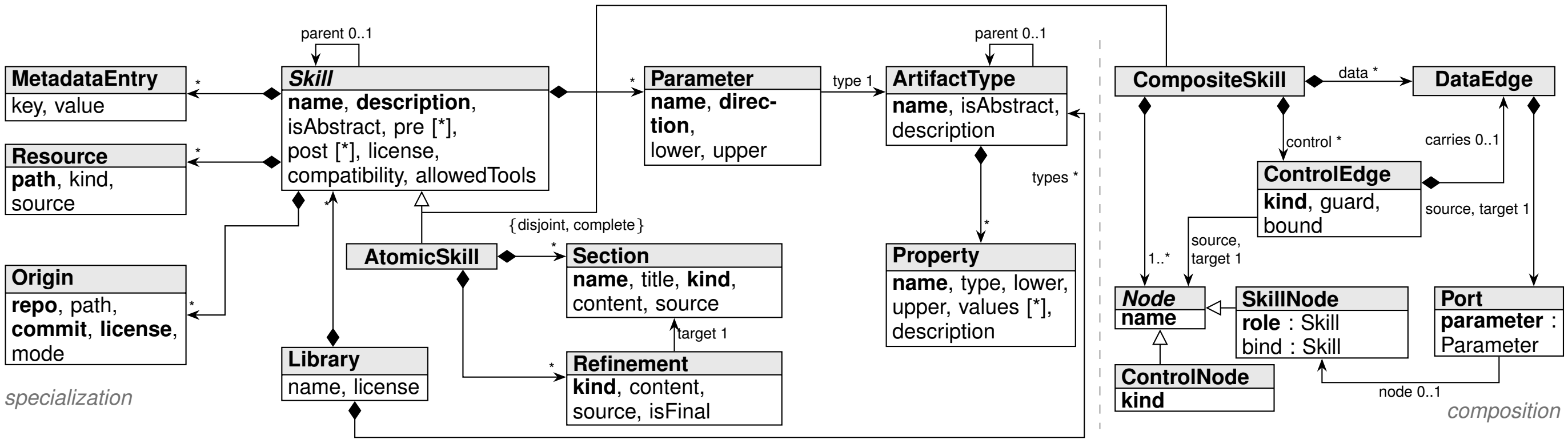

\section{Background}

% Skills
% Skill catalogues/repositories
% Skill standards
% Workflows
% Agentic frameworks for skill management. E.g., Spec-driven

\textbf{Agent skills.} 
A skill is a directory with a \texttt{SKILL.md} file and optional \texttt{scripts/}, \texttt{references/} and \texttt{assets/} folders. Its YAML frontmatter requires a name and a description, and may add a licence, compatibility notes, metadata and pre-approved tools. 
The Markdown body has no prescribed structure, and the specification defines no relation between skills~\cite{AgentSkillsSpec}. 
Agents load names and descriptions at startup, read the body when a task matches a description, and open the other files only when needed~\cite{Zhang2025AgentSkills}.
\textbf{Skill libraries in practice.} Most skills reused from registries remain near-verbatim~\cite{Gao2026Registry}. Jia et al. observed that about 8.92\% of skills depend on others, but only 1.40\% declare dependency-like metadata~\cite{Jia2026SkillBOM}. In a public discussion, practitioners recently asked for skill inheritance with a predictable resolution order and a record of where each instruction comes from~\cite{Anthropic380}. 
Workflows are equally implicit. Spec Kit chains commands from a project constitution to specification, plan, tasks and implementation~\cite{SpecKit}, and Superpowers chains planning, execution, test-driven development and review~\cite{Superpowers}.
Both describe these chains in natural language. %; only 3.9\% of software engineering skills are agent workflows~\cite{Cao2026SkillMarket}. 
Hence, in practice, skills are specialized by copying and extending, and composed with natural language instructions. Neither can be checked before execution.
%Skills are thus specialized by copying and composed in prose, and neither relation can be checked before execution.

\section{Design and Development}
\label{sec:des-dev}

Following design science (DS)~\cite{peffers2007design}, we build and evaluate DEFT to improve how skill libraries are engineered. Our research question is: \textbf{To what extent can a metamodel make the specialization and composition of agent skills explicit and checkable before they are released?}
This emerging research paper represents the first DS iteration. It builds the metamodel and its tools, demonstrates them on a running example, and evaluates them formatively~\cite{venable2016feds}. % for \emph{expressiveness}, the conventions from practice that \textsc{DEFT} represents; and \emph{checkability}, the ill-formed models it rejects and the contracts it leaves to review. 
Fig.~\ref{fig:metamodel} shows the two packages of \textsc{DEFT}. Below, we state its rules as constraints (T for specialization, C for composition). %, which are also given as OCL invariants~\cite{OMG2014OCL}.

% Specialization: herència tant per com ha d'actuar com en el moment sobre quan ha d'actuar (qui-quan-què-com). Abstracts. Interfaces. 

\textbf{Specialization.} A \emph{library} contains \emph{skills} and \emph{ artifact types}, each organized in its own specialization hierarchy (e.g., \sk{volere} specializing a \sk{specify-requirements} skill; or \sk{UserStory} specializing a \sk{requirement} artifact type).
A skill can be atomic or composite, and it comprises descriptive fields, \emph{resources}, \emph{origin} and \emph{metadata entries}, \emph{pre-} and \emph{postconditions}, and \emph{parameters} with a defined direction (\emph{in}, \emph{out} or \emph{inout}) and a \emph{lower} and \emph{upper} multiplicity. 
Following the template method pattern~\cite{Gamma1994Patterns}, each \emph{section} of an atomic skill can be of three kinds: \emph{final} ones define the invariant procedure, \emph{abstract} ones are variation points that concrete descendants must fill, and \emph{default} ones carry content that descendants may change. 
\emph{Refinements} change inherited skills and can also be of three kinds: \emph{implements} fills an abstract section, \emph{overrides} replaces a default one, and \emph{extends} appends to it. If a refinement is final, the refined section becomes invariant.
Skill resolution yields the instruction an agent receives, taking the sections of the root and applying each descendant's refinements. %; sections that a descendant declares follow the inherited ones.

The following constraints apply to specialization:

\begin{enumerate}[label=T\arabic*, leftmargin=*, nosep]
    \item Both hierarchies (i.e., skill and type) are acyclic. %; a skill has at most one parent skill, and a type at most one parent type.
    \item A concrete skill implements every abstract section it inherits.
    \item A refinement targets an inherited section of the matching kind, as resolved in the parent; final sections admit none.
    \item A redeclared parameter $p$ keeps its direction and narrows the inherited type, $\mathit{type}(p_\mathit{child}) \conf \mathit{type}(p_\mathit{parent})$; a redeclared artifact property narrows its multiplicity.
\end{enumerate}

% T4 lets a descendant narrow an input type, which violates behavioural substitutability~\cite{Liskov1994Subtyping}, and is a known source of type unsoundness~\cite{Castagna1995Covariance}. \textsc{DEFT} admits it because skill families narrow inputs by design (e.g., an acceptance-test skill accepts only user stories), and checks substitutability at composition time.

\textbf{Composition.} A \emph{composite skill} is a skill composed of other skills, arranged as a graph of steps. %of skill nodes and control nodes. 
%A skill node $n$ has a $\mathit{role}(n)$, the skill the step requires, typically abstract, and an optional $\mathit{bind}(n)$, the concrete specialization that performs it; a graph with every node bound is executable, otherwise it is a template.
Each \emph{skill node} has a \emph{role}, which is the kind of skill the step requires, usually an abstract one (e.g., \sk{specify-functional}). 
It may also have a \emph{binding}, which is the concrete specialization that performs it (e.g., \sk{user-stories}).
If every node resolves to a concrete skill, the workflow is executable, otherwise it is a template.
\emph{Data edges} connect \emph{ports}, from an output of one node to an input of another. 
\emph{Control edges} are of three kinds: \emph{sequence} orders nodes that exchange no data or leaves a decision under a \emph{guard}; \emph{invokes} runs a sub-skill inside its caller, which supplies its inputs; and \emph{repair} returns to an earlier node after a failure, with an \emph{iteration bound} and optionally an artifact. 
\emph{Control nodes} either branch (\emph{decision}) or end the workflow (\emph{final}).
%Checks use the bound skill of each node, or its role if unbound.

\begin{enumerate}[label=C\arabic*, leftmargin=*, nosep]
    \item Every binding of a node $n$ is concrete and specializes its role: $\mathit{bind}(n) \conf \mathit{role}(n)$.
    \item Every data edge from an output $o$ to an input $i$ is type-safe, $\mathit{type}(o) \conf \mathit{type}(i)$, and the upper bound of $o$ fits that of $i$.
    \item Every mandatory input receives a data edge or, if the node is invoked, a caller parameter of a conforming type.
    \item Without repair edges the graph is acyclic; repair edges are bounded; an invoked node is reached only through its caller.
    \item For every node $n$ and each way of reaching it (first entry or repair), the postconditions of its direct predecessors on that way, the guards along it and the workflow's preconditions jointly entail $\mathit{pre}(n)$.
\end{enumerate}

C1--C4 are decidable. C5 relates natural-language conditions, so \textsc{DEFT} lists its proof obligations for review. % by humans or LLM judges (see Section~\ref{sec:evaluation}).

% \subsection{Implementation}
% \label{sec:impl}

%%% ALT
We implemented \textsc{DEFT} as a Python package, with the metamodel also in Ecore. 
The checker implements T1--T4, C1--C4 and further well-formedness rules. 
A section can take its content from a third-party file pinned to a specific version, so reused skills are referenced instead of copied. 
A model-to-text transformation writes one standard \texttt{SKILL.md} per concrete skill and executable workflow, which existing agents can load without changes. Each generated file records where its sections come from.
We developed \textsc{DEFT} with an LLM-based coding agent, using spec-driven development. We wrote the specifications, followed the agent as it worked, and checked and edited everything it produced. The specifications, plans and tasks are in the replication package.

% We implemented \textsc{DEFT} as a Python package, with the metamodel also in Ecore, and models in YAML. The checker implements T1--T4, C1--C4 and well-formedness checks. %, and checks the example in under 0.1\,s. 
% Sections may contain placeholders filled by each descendant and read pinned third-party files, so reused skills are referenced, not copied.
% A model-to-text transformation writes one \texttt{SKILL.md} per concrete skill and executable workflow, with lineage, signature, origin and required skills under \texttt{metadata}, and a body with inputs, outputs, conditions and resolved sections with provenance.
% It bundles the licences of reused material, and its output passes the specification's validator, \texttt{skills-ref}~\cite{AgentSkillsSpec}.

%ASD-STE100

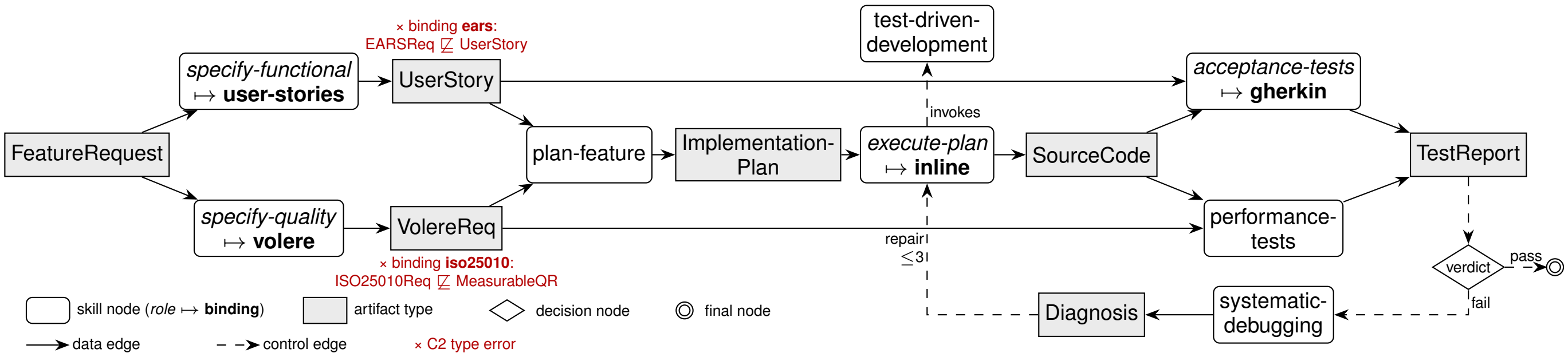
\begin{figure*}[t]
  \centering
  % Running example: one instance of the deliver-feature workflow (simplified).
% Skill nodes are rounded (role |-> binding); shaded boxes are the artifact types that data edges carry.
\begin{tikzpicture}[
  font=\scriptsize\sffamily, >=Stealth,
  sk/.style={draw, rounded corners=2pt, align=center, inner sep=2pt, minimum height=6.5mm, fill=white},
  art/.style={draw, fill=black!8, align=center, inner sep=2pt, minimum height=5mm},
  ctl/.style={draw, diamond, aspect=1.6, inner sep=0.6pt, font=\tiny\sffamily, fill=white},
  dat/.style={->},
  ctr/.style={->, dashed},
  lb/.style={font=\tiny\sffamily, inner sep=0.8pt},
  ko/.style={font=\tiny\sffamily, text=red!70!black, inner sep=0.5pt, align=center},
]
% ---------------------------------------------------------------- nodes
\node[art] (fr)  at (0.8,0)     {FeatureRequest};
\node[sk]  (fun) at (2.9,0.85)  {\textit{specify-functional}\\ $\mapsto$ \textbf{user-stories}};
\node[sk]  (qua) at (2.9,-0.85) {\textit{specify-quality}\\ $\mapsto$ \textbf{volere}};
\node[art] (us)  at (4.95,0.85) {UserStory};
\node[art] (vr)  at (4.95,-0.85){VolereReq};
\node[sk]  (pla) at (6.6,0)     {plan-feature};
\node[art] (ip)  at (8.55,0)    {Implementation-\\Plan};
\node[sk]  (imp) at (10.5,0)   {\textit{execute-plan}\\ $\mapsto$ \textbf{inline}};
\node[sk]  (tdd) at (10.5,1.4) {test-driven-\\development};
\node[art] (sc)  at (12.4,0)    {SourceCode};
\node[sk]  (acc) at (14.5,0.85) {\textit{acceptance-tests}\\ $\mapsto$ \textbf{gherkin}};
\node[sk]  (per) at (14.5,-0.85){performance-\\tests};
\node[art] (tr)  at (16.75,0)   {TestReport};
\node[ctl] (ver) at (16.75,-1.3){verdict};
\node[circle, draw, double, inner sep=1.6pt] (end) at (17.75,-1.3) {};
\node[sk]  (dbg) at (14.5,-1.85){systematic-\\debugging};
\node[art] (dg)  at (12.4,-1.85){Diagnosis};

% ---------------------------------------------------------------- data edges
\draw[dat] (fr) -- (fun);
\draw[dat] (fr) -- (qua);
\draw[dat] (fun) -- (us);
\draw[dat] (qua) -- (vr);
\draw[dat] (us) -- (pla);
\draw[dat] (vr) -- (pla);
\draw[dat] (us) -- (acc);
\draw[dat] (vr) -- (per);
\draw[dat] (pla) -- (ip);
\draw[dat] (ip) -- (imp);
\draw[dat] (imp) -- (sc);
\draw[dat] (sc) -- (acc);
\draw[dat] (sc) -- (per);
\draw[dat] (acc) -- (tr);
\draw[dat] (per) -- (tr);
\draw[dat] (dbg) -- (dg);

% ---------------------------------------------------------------- control edges
\draw[ctr] (imp) -- node[lb, right, pos=0.22] {invokes} (tdd);
\draw[ctr] (tr) -- (ver);
\draw[ctr] (ver) -- node[lb, above] {pass} (end);
\draw[ctr] (ver) |- node[lb, pos=0.25, right] {fail} (dbg);
\draw[ctr] (dg) -| node[lb, pos=0.75, left, align=right] {repair\\ $\leq$3} (imp);

% ---------------------------------------------------------------- C2 for alternative bindings
\node[ko, anchor=south] at ($(us.north)+(0,0.05)$) {\texttimes\ binding \textbf{ears}:\\ EARSReq $\not\sqsubseteq$ UserStory};
\node[ko, anchor=north] at ($(vr.south)+(0,-0.05)$) {\texttimes\ binding \textbf{iso25010}:\\ ISO25010Req $\not\sqsubseteq$ MeasurableQR};

% ---------------------------------------------------------------- legend (empty bottom-left area)
\begin{scope}[shift={(0.1,-1.8)}, lg/.style={lb, anchor=west}]
  \node[sk, minimum height=3mm, minimum width=5mm] (l1) at (0.25,0) {};
  \node[lg] at (0.55,0) {skill node (\textit{role} $\mapsto$ \textbf{binding})};
  \node[art, minimum height=3mm, minimum width=5mm] at (3.45,0) {};
  \node[lg] at (3.75,0) {artifact type};
  \node[ctl, minimum width=4mm, minimum height=2.5mm] at (5.55,0) {};
  \node[lg] at (5.85,0) {decision node};
  \node[circle, draw, double, inner sep=1.6pt] at (7.6,0) {};
  \node[lg] at (7.8,0) {final node};
  \draw[dat] (0,-0.4) -- (0.5,-0.4) node[lg] {data edge};
  \draw[ctr] (2.2,-0.4) -- (2.7,-0.4) node[lg] {control edge};
  \node[ko, anchor=west] at (4.45,-0.4) {\texttimes\ C2 type error};
\end{scope}
\end{tikzpicture}
  \caption{DEFT running example. Instructions to replicate are available at: \url{https://deft-skills.github.io/deft/guides/example.html}}
  \label{fig:example}
\end{figure*}

\section{Demonstration and Evaluation}
\label{sec:dem-eval}

%\subsection{Running Example}

% Skills from AgentSkills (Anthropic). 
% Three tasks from SDLC: (1) requirements specification, (2) implementation, (3) verification (testing). 
% One example: adding a new feature to an existing system.

Our running example implements a feature request in an existing system with a spec-driven process. 
We produced its skill models in the same supervised, spec-driven process defined above (Section~\ref{sec:des-dev}). 
Its library has 21 skills, six of which are abstract. 
Six of these 21 skills adapt or import ten skills of Spec Kit~\cite{SpecKit}, Superpowers~\cite{Superpowers} and \texttt{anthropics/skills}~\cite{AnthropicSkills}.
%: three families, four standalone skills and two workflows. 

\begin{usecase}{Running example: Implement new feature}
\small
\textbf{Feature request.} Users of a web service (FastAPI, SQLite) can reset their password through a link sent by e-mail.\\
\textbf{Requirements.} \emph{US-1} (user story): the link expires after 15 minutes and can be used once. \emph{QR-1} (Volere): the reset request responds in under 500\,ms (95th percentile) with 200 concurrent users.
\end{usecase}

\subsection{Demonstration}
\label{sec:demonstration}

Fig.~\ref{fig:example} shows one executable configuration of the \sk{deliver-feature} workflow, with each role bound to a concrete skill.
The two red labels mark bindings that are valid in their hierarchies but that the checker rejects in this workflow (C2).
These rejections follow from what each step must deliver. Acceptance tests produce Given/When/Then scenarios traced to user stories for people to review, and performance tests need a metric that ISO/IEC 25010 requirements may omit.
An agent could still write tests from EARS requirements, but not the artifacts this workflow promises.
The type error also points to a fix. Our second workflow, \sk{deliver-feature-iso}, keeps \sk{iso25010} and adds a step, \sk{quantify-quality}, that makes its requirements measurable.
%% ESBORREM - ho deixem fora de scope, i si això té èxit, pel full paper
% \textbf{Contracts.} We manually reviewed the eight C5 obligations of \sk{deliver-feature} revealing three original gaps: (i) acceptance tests require the existing tests to pass, which plan execution did not guarantee; (ii) performance tests require a production-like environment that nothing provided; and (iii) no postcondition ensured the promised feature branch. We fixed all three and assessed to what extent LLMs can judge C5. 
% A co-author who had not taken part in designing \textsc{DEFT} and three LLM judges (Claude Opus 5.5, Gemini 3.1 Pro, GPT-6 Astra) reviewed the 16 obligations of both versions. 
% All found the three gaps, and the LLM judges agreed with the human at Cohen's $\kappa = 0.86$ (Claude, Gemini) and $0.61$ (GPT). 
% All four flagged an additional obligation, and the human one more, both of which we then fixed after a shared discussion. Full evaluation traceability is available in the replication package.
From these models, \textsc{DEFT} generates 15 skills that pass the validator of the specification.
Given the feature request, Claude Code followed the generated workflow without human input. 
A failing load test sent the workflow once through the repair loop, and the final test suite passed.
\textsc{DEFT} thus works from models to skills that an existing agent uses, and the replication package explains how others can extend it with new skills, workflows, artifact types or checks.

\subsection{Evaluation}
\label{sec:evaluation}

\textbf{Functional correctness.} We tested whether the checker accepts valid models and rejects faulty ones.
It accepts the running example without violations, and the 36 automated tests of the package cover every constraint.
To test rejection, we used mutation analysis~\cite{Jia2011Mutation} with 21 operators, each breaking one constraint (e.g., binding an abstract skill, refining a final section, connecting incompatible ports or removing a repair bound).
Applied to the running example, they produced 311 faulty models, and the checker rejected all of them under the intended constraint (252 under that constraint alone).
Of the 16 possible binding configurations of each workflow, the checker accepts 4 and rejects 12 with C2 errors, which appear only when hierarchies and workflows are checked together.

\begin{table}[t]
\centering
\caption{Coverage of conventions (\checkmark\ full, $\circ$ partial, -- none).}
\label{tab:coverage}
\scriptsize
\setlength{\tabcolsep}{3pt}
\begin{tabular}{@{}lp{3.65cm}c@{}}
\toprule
Convention & \textsc{DEFT} representation & Cov. \\
\midrule
Per-domain references~\cite{AnthropicBestPractices} & abstract skill, specializations & \checkmark \\
Fork and adapt~\cite{Wu2026Adaptation} & refinements & \checkmark \\
Shared base content~\cite{Anthropic380,SpecKit} & final ancestor sections, placeholders & \checkmark \\
Override / append~\cite{Anthropic380} & \emph{overrides} / \emph{extends} a default & \checkmark \\
Provenance~\cite{Anthropic380} & sources in $\mathit{resolve}(s)$ & \checkmark \\
Prose dependency~\cite{Jia2026SkillBOM,Superpowers} & \emph{invokes} and data edges & \checkmark \\
Router, handoff~\cite{Anthropic380,SpecKit} & composite skill & \checkmark \\
Prose contracts~\cite{SpecKit} & pre-/postconditions, C5 & \checkmark \\
Bundled scripts~\cite{AgentSkillsSpec} & inherited resources & \checkmark \\
Deny~\cite{Anthropic380} & empty default; final by design & $\circ$ \\
Run-time skill choice~\cite{Superpowers} & decision node, one node per option & $\circ$ \\
Embedded process graph~\cite{Superpowers} & graph of skills, not of steps & $\circ$ \\
Mixins~\cite{Anthropic380} & single inheritance (T1) & -- \\
Run-time extension hooks~\cite{SpecKit} & not modelled & -- \\
\bottomrule
\end{tabular}
\end{table}

\textbf{Functional completeness.} We analysed whether \textsc{DEFT} can represent the conventions that practitioners use to structure and relate skills. 
To this end, we collected 14 conventions from open standards~\cite{AgentSkillsSpec}, official authoring guidance~\cite{AnthropicBestPractices}, empirical studies of skill reuse~\cite{Jia2026SkillBOM,Wu2026Adaptation}, practitioner discussions~\cite{Anthropic380}, and skill libraries~\cite{SpecKit,Superpowers}.
We then mapped each one to \textsc{DEFT} as full, partial or none, depending on whether a construct represents it directly, only with a workaround, or not at all (Table~\ref{tab:coverage}).
\textsc{DEFT} fully represents 9 conventions and partially represents 3. For example, a workflow binds each role before it runs, so letting the agent choose between skills at run time needs a decision node with one branch per option. 
Mixins and run-time extension hooks are not covered yet.

\textbf{Maintainability.} We measured the content that authors must keep up to date, since text repeated across skills has to be changed in every copy.
In the running example, authors write 2.7k tokens of models and reference 4.5k tokens of pinned upstream skills without editing them. The 15 generated skills total 13.9k tokens, and 3.6k of them (26\%) repeat across skills, which a hand-written library must keep in sync.
We also re-modelled a library we did not design, the ten Spec Kit commands, as one family. Four sections that appeared in 28 copies each became one ancestor section, with placeholders for the lines that differ. \textsc{DEFT} reproduces all ten commands exactly from 23.6k instead of 29.6k tokens (20\% fewer), and the one copy that differed became an explicit override.

% \textbf{Checkability.} We seeded faults through mutation analysis %~\cite{Jia2011Mutation} 
% with 21 operators, each violating one constraint (e.g., binding an abstract skill, refining a final section, an ill-typed data edge, an unbounded repair), which were applied in the running example. 
% The original models yield no violation, and the checker reports all 311 mutants under the targeted constraint, 252 only under it.
% As the operators derive from the constraints, this verifies the checker against its own specification.
% Each workflow has four variation points (i.e., functional and quality notation, executor, acceptance-test style), yielding 16 configurations per workflow, but only 4 of them are well formed. Rejected variants raise a C2 type error. Checking each hierarchy independently would not catch these errors.

\section{Discussion}

\textbf{Governing skills as software artifacts.} \textsc{DEFT} gives researchers and practitioners three points of control. At \emph{design}, section kinds state what a variant may change. No variant can drop a mandatory step, and every change keeps its source. 
At \emph{use}, the checker validates bindings, and each step declares the artifacts it delivers for people to review. Contracts that cannot be decided become review obligations.
At \emph{dissemination}, generated skills follow the open standard and declare their lineage, origin and dependencies~\cite{Jia2026SkillBOM}.
They reference pinned upstream content with its licences, so families keep a single source of truth instead of copies in which smells persist~\cite{Hong2026Smells} and clones drift~\cite{Zhu2026Clones}. In our example, such copies would make up a quarter of the generated skills, and in Spec Kit one copy already differed from the others.
These checks govern the models, but a well-formed workflow does not ensure that an agent follows it.
\textbf{Beyond software engineering.} Only the generated library is domain-specific. Skill families, typed artifacts and contracts describe any procedure that organizations share, adapt and chain. Domains such as healthcare, whose skills must be adapted to local procedures~\cite{Xu2026Healthcare}, can reuse \textsc{DEFT} by defining their own types and families.
% Below we summarize the main takeaways from the scope of this preliminary version of \textsc{DEFT}.
% \textbf{Specialization and composition are interdependent and provide crossed value.} The two dimensions cannot be modelled apart. The validity of a workflow depends on which requirement skill it binds (e.g., a performance test needs a measurable quality requirement). This is particularly relevant in the context of software engineering practices. \todo{expand, not happy}
% \textbf{Skills as software artifacts.} Treating skills as model elements makes them versionable, comparable and reusable through the same mechanisms software engineering applies to code~\cite{Atkinson2003MDD,Schmidt2006MDE}.
% Generated skills inherit a single source of truth, replacing the copies through which flaws propagate~\cite{Zhu2026Clones} and in which smells persist~\cite{Hong2026Smells}.
% Skills and bindings also become configuration items: a bound composite skill is a configuration open tobaselining and change control~\cite{SWEBOK4}, whose declared dependencies need no after-the-fact recovery~\cite{Jia2026SkillBOM}. \todo{support with results}.
% \textbf{Generalization.} Beyond SE, applicable to any domain.
\textbf{Threats to validity.} We designed the running example and selected and coded the conventions, which may favour our analysis. Reusing public skills partly mitigates this. 
We produced the skill models with a coding agent, but we assess the metamodel, not the quality of these skills.
The mutation operators derive from the constraints, so they test the checker against its own specification, not whether the constraints are the right ones.
Finally, we measure maintainability only as content volume, which leaves out the effort needed to understand and change a skill.
%Finally, our tool lists the guarantees of all direct predecessors of a node together, which can overstate what holds on a first entry.

% Specialization + composition are crossed edges. E.g.,  writing a performance test without clear NFRs does not make sense.

% SE-angle: skills as first-degree software artifacts. Versionable, maintanable, evolvable, comparable, reusable.

% SE-angle but generalizable to any domain.

\section{Future Plans}
\label{sec:future}

A second design science iteration will generalize \textsc{DEFT} and validate it with agents and practitioners.
\textbf{Design.} We will extend the metamodel to achieve full coverage of Table~\ref{tab:coverage}, and we will expand the catalogue across the software engineering lifecycle with skills from registries and prior studies~\cite{Wu2026Adaptation,Gao2026Registry}. 
Furthermore, we plan to explore and study the use of controlled natural language in sections, inspired by a practitioner report of fewer rule violations in agent output under the ASD-STE100 controlled language~\cite{SimpleEnglish}.
\textbf{Demonstration.} We will run the generated workflows with several coding agents and measure how well they follow them, in terms of traversed edges, respected contracts, produced artifacts and repairs.
\textbf{Evaluation.} We will compare generated and hand-written skills on smells~\cite{Hong2026Smells}, duplication, tokens, runtime~\cite{Lulla2026AgentsMD} and task success, and measure the effort needed to change them.
We will also study whether LLM judges can review C5 obligations as reliably as people, and assess perceived usefulness and ease of use~\cite{Davis1989TAM} with teams that govern skills.

\section{Related Work}
\label{sec:related}

\textbf{Skill libraries.} SkillDAG records dependency, conflict and specialization relations as typed edges that guide skill selection~\cite{Bai2026SkillDAG}. 
AgentSkillOS orchestrates retrieved skills as DAG pipelines~\cite{Li2026AgentSkillOS}. 
GraSP compiles skills into typed DAGs with precondition--effect edges~\cite{Xia2026GraSP}. 
SkillOps mines typed contracts from execution logs, accepts a step only if its artifact matches the next skill's input type, and inserts adapters otherwise~\cite{Pu2026SkillOps}. 
These works structure skills for agents at task time, while \textsc{DEFT} lets practitioners author and check specialization and composition before release.
\textbf{Governance.} Skill governance has focused on run time, with trust levels that decide when a human gate fires~\cite{Metere2026Verifiable} and monitors that bind authorization to a skill's dependency closure~\cite{Zhu2026ClosureBound}. \textsc{DEFT} governs design and composition.
\textbf{Instructions as artifacts.} Research treats prompts as programs~\cite{Liang2025Prompts} and agent context files as artifacts that evolve like configuration code~\cite{Chatlatanagulchai2026AgentREADMEs}. 
Model-driven engineering has been applied to prompts~\cite{Clariso2023MDPE} and LLM-based multi-agent systems~\cite{PontesMiranda2026MDE}.

\section{Conclusions}

Agent skills can turn software engineering activities into artifacts that agents execute. Today, these skills are written, reused and chained as unrelated prose.
\textsc{DEFT} makes their specialization and composition explicit, and checks both together because skill families narrow their inputs.
Applied to a library built on public skills, its checker rejects every seeded structural and type fault before any agent runs. \textsc{DEFT} represents most conventions in practice, and it reduces the content that authors have to keep in sync.
Contracts that cannot be checked automatically become obligations for people to review.
This evidence is preliminary, as it comes mostly from one library that we designed. Still, it suggests that skills can be engineered like other software artifacts, as families that are checked before release and distributed with their lineage.
We release \textsc{DEFT} as open source so that skill authors, toolkit maintainers and registries can reuse and extend it.

% \section*{Data Availability Statement}

% \href{https://anonymous.4open.science/r/deft-F7FE/}{Replication package} with the metamodels, models, skills, experiments and documentation, and a \href{https://anonymous.4open.science/w/deft-F7FE/}{website} with web access to the catalogue.

\section*{Acknowledgments}
This work has been supported by funding from the HIVEMIND project – Horizon Europe call HORIZON-CL4-2024-DIGITAL-EMERGING-01 under Grant Agreement Number 101189745.

% \section*{Acknowledgments}

% Acknowledgments to be disclosed upon acceptance.
% Space reserved for camera-ready edition.

%\clearpage
\bibliographystyle{ieeetr}
\bibliography{ref}

\end{document}